\documentclass[lettersize,journal]{IEEEtran}
\usepackage{amsmath,amsfonts}
\usepackage{algorithmic}
\usepackage{algorithm}
\usepackage{array}
\usepackage[caption=false,font=normalsize,labelfont=sf,textfont=sf]{subfig}
\usepackage{textcomp}
\usepackage{stfloats}
\usepackage{url}
\usepackage{verbatim}
\usepackage{graphicx}
\usepackage{cite}
\begin{document}

\title{Secure Multi-Modal Federated Semantic Communication Framework Against Semantic Mismatch Poisoning Attacks}

\author{\IEEEauthorblockN{Yushi Wang\textsuperscript{1}, Zhengxin Yu\textsuperscript{1}, Guhan Zheng\textsuperscript{2}, Haris Pervaiz\textsuperscript{3}, Weizhi Meng\textsuperscript{1}}

\IEEEauthorblockA{\textsuperscript{1}School of Computing and Communications, Lancaster University, LA1 4YW, United Kingdom.}

\IEEEauthorblockA{\textsuperscript{2}School of Communication and Information Engineering, Shanghai University, 200444, China.}

\IEEEauthorblockA{\textsuperscript{3}School of Computer Science and Electronic Engineering, University of Essex, CO4 3SQ, United Kingdom.}

\IEEEauthorblockA{Email: \{y.wang216, z.yu8, w.meng3\}@lancaster.ac.uk; gzheng@shu.edu.cn; haris.pervaiz@essex.ac.uk}

}

\maketitle

\begin{abstract}

Federated learning (FL) enables users to utilize distributed semantic communication (SemCom) to collaboratively update individual multi-modal semantic encoders and associated semantic knowledge base (SKB) without sharing raw data. However, this multi-user collaborative update process exposes SKB to corrupted local semantic updates. Malicious users can poison local multi-modal training data by deliberately manipulating cross-modal pairings, while keeping each individual modality visually or semantically plausible. These mismatched pairs can result in distorted local semantic alignment, inject incorrect cross-modal relations into the SKB, and gradually contaminate the global semantic model through repeated federated aggregation. In this paper, we propose a novel secure multi-user, multi-modal FL framework against semantic mismatch poisoning. We create a robust multi-modal adapter to project heterogeneous features into a unified similarity space for explicit cross-modal assessment. A dual-granularity confidence filtering mechanism is designed to evaluate semantic reliability at token and sample levels, suppressing poisoned pairs in local training. Confidence-weighted aggregation further mitigates unreliable updates while preserving useful user heterogeneity. Simulations on multi-modal alignment tasks demonstrate that our framework achieves more stable convergence and reduces the mismatch-induced performance degradation by approximately 78\% and 47\% compared with classic FL and potential feasible Byzantine-robust FL baselines, respectively.

\end{abstract}

\begin{IEEEkeywords}
Semantic communication, Federated learning, Multi-modal learning, semantic knowledge base, Data poisoning.
\end{IEEEkeywords}

\section{Introduction}

Semantic communication (SemCom) improves communication efficiency by transmitting task-relevant semantic information rather than recovering every source symbol \cite{lu2023semantics}. In a SemCom system, the semantic encoder and decoder are typically supported via a shared semantic knowledge base (SKB), which provides common semantic priors for interpreting the transmitted semantic representations \cite{shi2021semantic}. As SemCom moves from single-modal point-to-point transmission to multi-user and multi-modal edge networks, the semantic model and the associated SKB needs to be continuously updated across users, modalities, and changing environments. However, centralized semantic updating is often infeasible in practical edge networks. Individual devices usually possess limited and heterogeneous local data, while directly uploading raw multi-modal observations may violate privacy constraints and increase communication overhead. Multiple users must collaboratively maintain the shared semantic model and the associated SKB without exposing their raw data. Federated learning (FL) provides a practical solution by allowing users to train local semantic models and upload model updates for aggregation without exposing raw observations \cite{zheng2024mobility, qin2021federated}. In FL-based multi-modal SemCom, the key issue is not only to learn effective representations for individual modalities, such as images, text, audio, and video \cite{zhang2024unified}, but also to maintain reliable modal alignment, \emph{i.e.}, the semantic correspondence between different modalities \cite{hu2023cross}. Such correspondence allows heterogeneous observations referring to the same concept to be consistently interpreted through the shared SKB.

This dependence on cross-modal correspondence introduces a core security challenge in FL-based multi-modal SemCom. A malicious participant can keep each individual modality semantically plausible while deliberately pairing it with an unrelated sample from another modality \cite{yang2023data}. For example, an image may be paired with an irrelevant text description, and both the image and the text may still look valid when examined separately. This attack is different from conventional FL poisoning. Instead of corrupting labels, gradients, or model updates, semantic mismatch poisoning directly attacks the cross-modal relations used to train semantic encoders and update the SKB. Such poisoned data is difficult to identify from symbol-level validity or communication behavior alone. The malicious user can still follow the standard FL protocol and upload model updates in the expected format. Once involved in local training, these mismatched pairs degrade modal alignment and mislead semantic interpretation \cite{hu2023robust}.

Semantic mismatch poisoning threatens the shared semantic model because the poisoned correspondence is learned during local semantic alignment and then propagated through standard federated aggregation. As the SKB provides common semantic grounding for the encoder and decoder, such corruption can cause unreliable semantic mapping, inaccurate semantic reconstruction, and degraded downstream inference. However, identifying such unreliable semantic updates at the server side is challenging, because benign users may also produce diverse model updates due to heterogeneous sensing conditions, local data distributions, and modality quality. As a result, conventional Byzantine-robust aggregation methods that mainly exclude anomalous updates are not sufficient in this scenario. Such binary exclusion may remove useful edge-distribution knowledge together with poisoned updates, thereby limiting model adaptation and generalization.

A robust defense should therefore evaluate the semantic reliability of local information, suppress mismatched cross-modal relations before they corrupt the SKB, and preserve useful heterogeneous contributions from benign users. However, existing studies do not fully address these requirements. Secure SemCom studies predominantly focus on protecting semantic information during transmission or inference, including semantic information leakage, model inversion, adversarial perturbations, and misuse of learned semantic representations \cite{yang2024secure,shen2023secure,wang2024privacy}. They do not directly examine whether the cross-modal correspondence used for collaborative semantic updating is reliable. Multi-modal SemCom studies exploit images, text, audio, and video to improve task-oriented transmission, semantic reconstruction, and inference performance \cite{jiang2024large,luo2022multimodal}. However, such works assume that the modal pairs used for training are correctly matched, although mismatched cross-modal pairs are known to degrade cross-modal representation learning \cite{huang2021learning}. Robust FL and Byzantine-resilient aggregation methods suppress malicious users by detecting abnormal model updates in the parameter or gradient space \cite{blanchard2017machine,yin2018byzantine}. Nevertheless, semantic mismatch poisoning captured within this work is different from conventional update-level attacks, and is closely related to data poisoning against multi-modal encoders \cite{carlini2024poisoning}. Malicious users may follow the standard FL protocol and upload model updates in the expected format, while the actual corruption comes from mismatched multi-modal pairs used in local training. Therefore, detecting abnormal updates alone is not sufficient.

To bridge the above mentioned research gap, we propose a FL-based framework that protects the shared SKB by evaluating cross-modal reliability during local training and reducing the influence of unreliable semantic relations during aggregation. Our framework introduces a lightweight multi-modal semantic adapter as a protective layer. The main contributions are summarized as follows:

\begin{itemize}
    \item We propose a robust collaborative semantic alignment framework for FL-based multi-modal SemCom under semantic mismatch poisoning. The framework decouples heterogeneous feature extraction from trainable semantic alignment and employs a robust multi-modal adapter as a structured semantic alignment layer. By mapping heterogeneous encoder outputs into a unified similarity space, the adapter models cross-modal relations and provides measurable semantic evidence for evaluating the reliability of local multi-modal pairs before their updates are incorporated into the shared SKB.
    
    \item We develop a correspondence-aware dual-granularity reliability evaluation mechanism for poisoned multi-modal pairs. The token-level evaluation measures whether a matched pair contains sufficient local region-token semantic support, while the sample-level evaluation examines whether the positive cross-modal relation can be clearly distinguished from mismatched relations within the batch. By combining these two levels, the framework suppresses unreliable semantic relations during local training and reduces the accumulation of poisoned alignment information in the shared SKB.
    
    \item We validate the proposed framework in a practical multi-user multi-modal case study and demonstrate consistent gains over classic and robust FL baselines. In particular, the proposed framework reduces the mismatch-induced performance drop by approximately 78\% compared with classic FL methods, and 47\% compared with potential Byzantine-robust FL solutions under increased mismatch intensity.
\end{itemize}


\begin{figure*}[t] 
\centering
\includegraphics[width=0.7\textwidth]{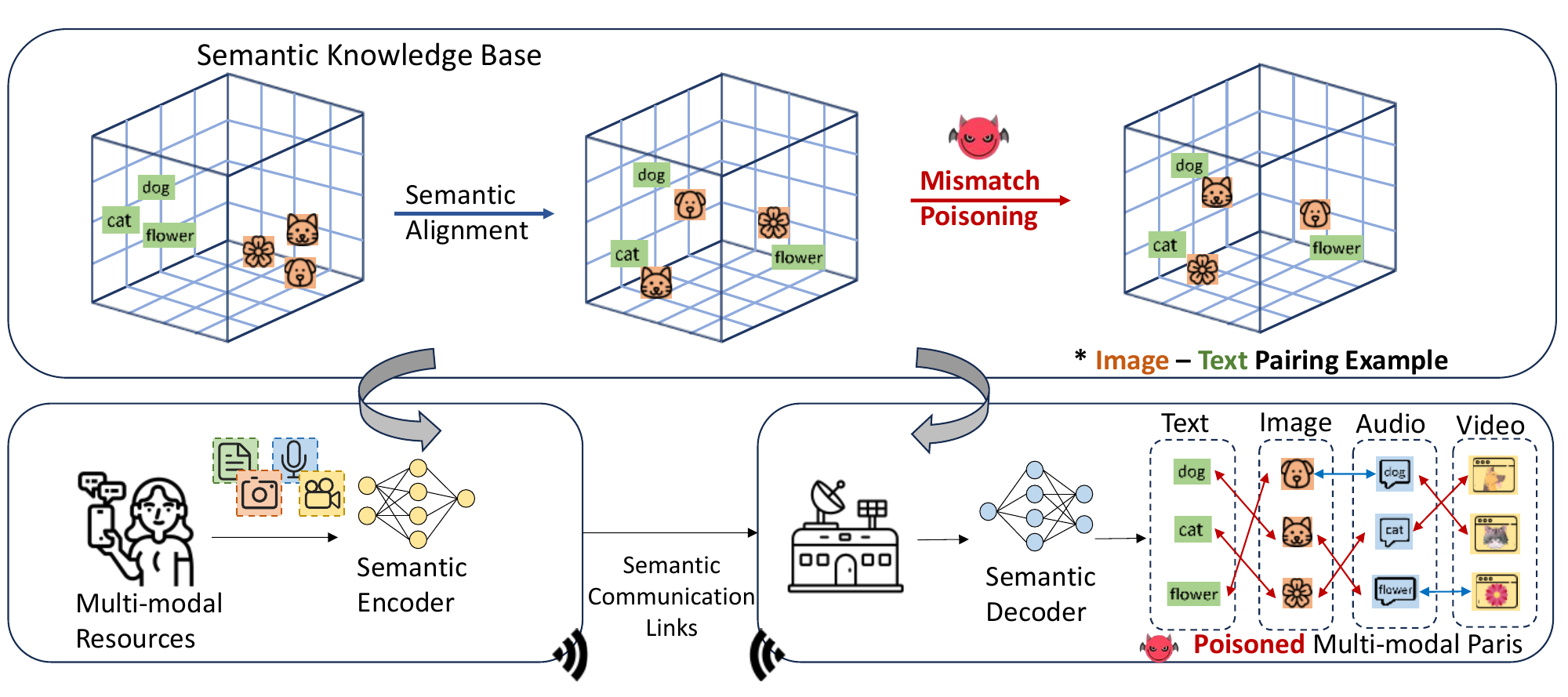} 
\caption{The multi-modal SemCom framework and semantic level poisoning.} 
\label{1}
\end{figure*}

\section{System Model}

\subsection{Mobile Multi-User Network}
We consider a mobile multi-user semantic communication network consisting of $K$ distributed users and one edge server. The user set is denoted by $\mathcal{K}=\{1,\ldots,K\}$. The edge server coordinates the collaborative updating of semantic models, while users collect and process local multi-modal observations.

At communication round $t$, the position of user $k$ is denoted by $\mathbf{p}_k^{(t)} = [x_k^{(t)}, y_k^{(t)}]^T$, and its velocity is $\mathbf{v}_k^{(t)} = [v_{x,k}^{(t)}, v_{y,k}^{(t)}]^T$. The mobility follows the discrete-time model:
\begin{equation}
    \mathbf{p}_k^{(t+1)} = \mathbf{p}_k^{(t)} + \mathbf{v}_k^{(t)}\Delta t,
\end{equation}
where $\Delta t$ is the interval between two consecutive communication rounds. This mobility model characterizes the dynamic edge environment considered in this work.

\subsection{Multi-Modal Semantic Representation}
Each user $k$ maintains a private multi-modal dataset at the round $t$:
\begin{equation}
    \mathcal{D}_k^{(t)}
    =
    \{(\mathbf{x}^{v}_{k,i},\mathbf{x}^{t}_{k,i})\}_{i=1}^{N_k^{(t)}}.
\end{equation}
Here, $\mathbf{x}^{v}_{k,i}$ and $\mathbf{x}^{t}_{k,i}$ denote the visual and textual observations of the $i$-th sample at user $k$, respectively. In a clean multi-modal pair, the two modalities describe the same underlying semantic concept.

The local visual and textual encoders are denoted by $f_k^v(\cdot;\boldsymbol{\phi}_k^v)$ and $f_k^t(\cdot;\boldsymbol{\phi}_k^t)$, respectively. The extracted heterogeneous semantic features are:
\begin{equation}
    \mathbf{H}_{k,i}^{v}
    =
    f_k^v(\mathbf{x}_{k,i}^{v};\boldsymbol{\phi}_k^v)
    \in
    \mathbb{R}^{n^v_{k,i} \times d^v_k},
\end{equation}
\begin{equation}
    \mathbf{H}_{k,i}^{t}
    =
    f_k^t(\mathbf{x}_{k,i}^{t};\boldsymbol{\phi}_k^t)
    \in
    \mathbb{R}^{n^t_{k,i} \times d^t_k}.
\end{equation}
Due to data and model heterogeneity, the feature dimensions $d^v_k$ and $d^t_k$ may vary across users. These heterogeneous features serve as local semantic observations for subsequent collaborative alignment.

\subsection{Federated Collaborative Updating}
To optimize semantic alignment without sharing raw data, users perform FL to update the trainable semantic alignment parameters $\boldsymbol{\theta}$. At round $t$, the server broadcasts the global model $\boldsymbol{\theta}^{(t)}$. Each user updates it to $\boldsymbol{\theta}_k^{(t)}$ using $\mathcal{D}_k^{(t)}$. The server then performs weighted aggregation:
\begin{equation}
    \boldsymbol{\theta}^{(t+1)}
    =
    \sum_{k=1}^{K}
    \omega_k^{(t)}
    \boldsymbol{\theta}_k^{(t)},
    \quad
    \sum_{k=1}^{K}
    \omega_k^{(t)}
    =
    1,
\end{equation}
where $\omega_k^{(t)}$ denotes the aggregation weight of user $k$. Since the edge server cannot verify users' local multi-modal data, semantic mismatches in $\mathcal{D}_k^{(t)}$ can corrupt the global semantic alignment model and gradually degrade the shared SKB, motivating the robust framework in Section IV.

\section{Threat Model and Problem Formulation}

\subsection{Semantic Mismatch Poisoning}
In multi-modal semantic communication, the reliability of a training sample depends not only on the quality of each individual modality but also on the correctness of the cross-modal correspondence. For a clean image-text pair $(\mathbf{x}_{k,i}^{v},\mathbf{x}_{k,i}^{t})$, the two modalities are expected to describe the same underlying semantic concept. Semantic mismatch poisoning corrupts this correspondence while preserving the plausibility of each individual modality.

For a malicious user $k$, a poisoned pair can be constructed by replacing the matched textual observation with an unmatched one: $\tilde{\mathbf{x}}_{k,i}^{t} = \mathbf{x}_{k,j}^{t} (j\neq i)$, forming the poisoned pair $\tilde{\mathbf{z}}_{k,i} = (\mathbf{x}_{k,i}^{v},\tilde{\mathbf{x}}_{k,i}^{t})$. The poisoned local dataset is denoted by $\tilde{\mathcal{D}}_k^{(t)} = \mathcal{D}_{k,c}^{(t)} \cup \mathcal{D}_{k,p}^{(t)}$, where $\mathcal{D}_{k,c}^{(t)}$ and $\mathcal{D}_{k,p}^{(t)}$ denote the clean and poisoned subsets, respectively. The poisoning intensity of user $k$ is defined as $\rho_k^{(t)} = |\mathcal{D}_{k,p}^{(t)}| / |\tilde{\mathcal{D}}_k^{(t)}|$.

\subsection{Adversary Capability}
Let $\mathcal{A}\subset\mathcal{K}$ denote the set of malicious users and $\mathcal{B}=\mathcal{K}\setminus\mathcal{A}$ denote the set of benign users. For each malicious user $k\in\mathcal{A}$, the adversary aims to degrade the global semantic alignment by manipulating local image-text pairings. 

To ensure the attack remains stealthy, the malicious users strictly follow the standard FL protocol and upload model updates in the same format as benign users. This renders the attack difficult to identify through conventional communication patterns. Furthermore, multiple malicious users may coordinate their poisoned pairings to amplify their influence on the aggregated model. However, the adversary cannot access the private datasets of benign users or compromise the edge server and communication links.

\subsection{Robust Semantic Alignment Objective}
The defender aims to learn robust global semantic alignment parameters under poisoned local updates. Since the edge server cannot inspect users' raw multi-modal data, it cannot directly determine whether a local update is generated from clean or mismatched pairs. Moreover, directly excluding suspicious users may discard valuable heterogeneous data from benign edge users. Therefore, the defense should suppress unreliable semantic information while preserving useful user diversity.

To formalize this, the robust semantic alignment objective is formulated as:
\begin{equation}
    \min_{\boldsymbol{\theta}} \sum_{t=0}^{T-1} \sum_{k=1}^{K} \alpha_k^{(t)} \sum_{i=1}^{N_k^{(t)}} m_{k,i}^{(t)} \ell_{\mathrm{align}} \left( \boldsymbol{\theta}; \mathbf{x}_{k,i}^{v}, \mathbf{x}_{k,i}^{t} \right),
\end{equation}
where $m_{k,i}^{(t)} \in [0,1]$ denotes the reliability indicator of the $i$-th pair at user $k$, and $\alpha_k^{(t)}$ denotes the reliability-aware contribution weight of user $k$ during federated aggregation. The proposed framework addresses this problem through dual-granularity confidence filtering and confidence-weighted aggregation.

\begin{figure*}[t] 
\centering
\includegraphics[width=0.8\textwidth]{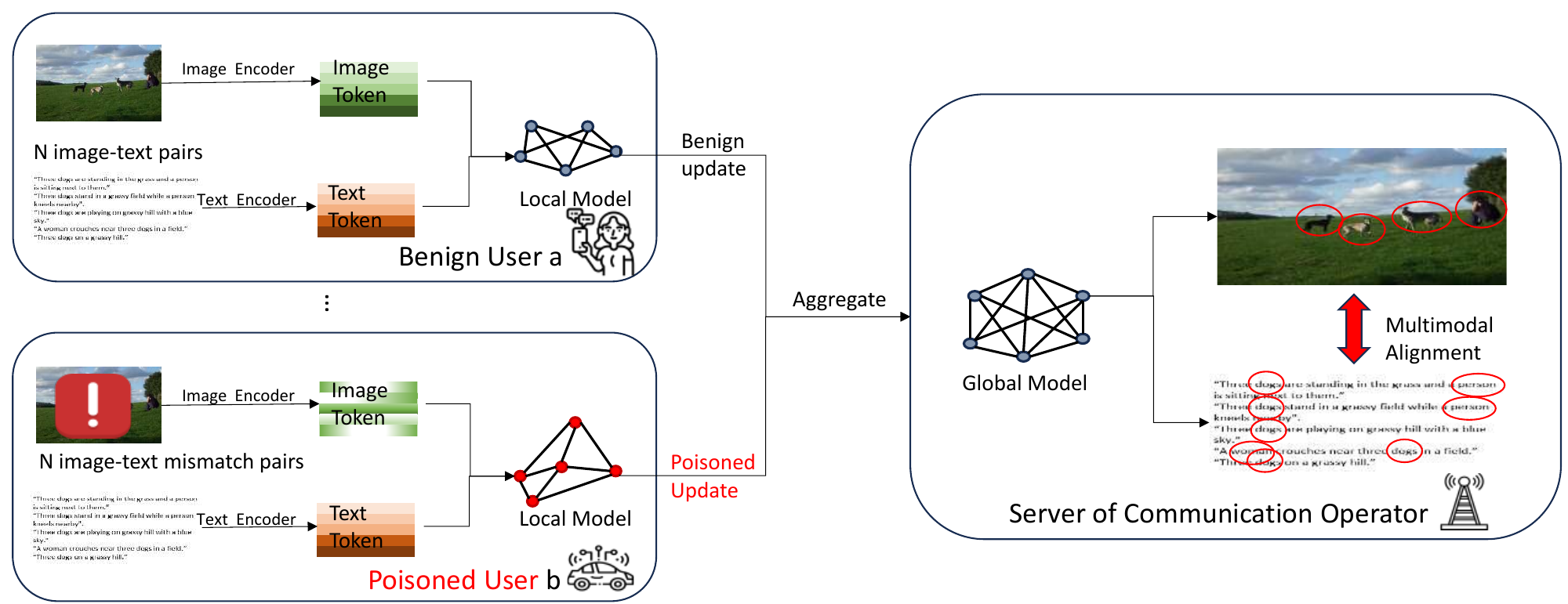} 
\caption{Collaborative semantic updating with poisoned users.} 
\label{1}
\end{figure*}
\section{The Proposed Framework}

In this section, we present our secure and robust framework for multi-modal multi-user SemCom, detailing the design of the multi-modal adapter and the confidence filtering mechanism.

\subsection{Heterogeneous Federated Architecture}
To address the inherent modal and model heterogeneity in multi-modal networks, our framework decouples feature extraction from semantic alignment. Instead of updating the entire encoder, each user retains a frozen heterogeneous encoder that serves solely as a fixed feature extractor. All users collaboratively update only a unified robust multi-modal adapter. This adapter maps heterogeneous local features into a shared semantic space aligned with the SKB. During federated aggregation, only the lightweight adapter parameters are exchanged rather than full encoder weights, substantially reducing communication overhead while avoiding structural conflicts from aggregating heterogeneous architectures.

\subsection{Multi-Modal Adapter}
To establish semantic correspondence between images and text, the adapter constructs a similarity matrix that explicitly models multi-modal relationships. Image region features and text token features are treated as nodes in a dynamic semantic graph comprising both intra-modal and multi-modal edges. Specifically, the adapter projects the local features $\mathbf{H}_{k,i}^{v}$ and $\mathbf{H}_{k,i}^{t}$ into a shared dimension $d$, as the image region features $\mathbf{R} \in \mathbb{R}^{n_r \times d}$ and text token features $\mathbf{C} \in \mathbb{R}^{n_c \times d}$. The adapter constructs a unified similarity matrix $\mathbf{S}$ with a block structure:
\begin{equation}
    \mathbf{S} = \begin{bmatrix} \mathbf{S}_{VV} & \mathbf{S}_{VT} \\ \mathbf{S}_{TV} & \mathbf{S}_{TT} \end{bmatrix}
\end{equation}
where $\mathbf{S}_{VV}$ and $\mathbf{S}_{TT}$ represent intra-modal similarities, $\mathbf{S}_{VT}$ and $\mathbf{S}_{TV}$ represent cross-modal similarities between visual and textual representations. Intra-modal similarities are computed using Gaussian-kernel functions with top-$k$ sparsification. For instance, the visual intra-modal similarity is computed as:
\begin{equation}
    (\mathbf{S}_{VV})_{ij} =
    \begin{cases}
        \exp\left(-\frac{\|\mathbf{r}_i - \mathbf{r}_j\|_2^2}{\sigma^2}\right), & j \in \mathcal{N}_k(\mathbf{r}_i) \\
        0, & \text{otherwise}
    \end{cases}
\end{equation}
where $\sigma$ is the bandwidth parameter of the Gaussian kernel and $\mathcal{N}_k(\mathbf{r}_i)$ represents the $k$-nearest neighbors to maintain sparsity. Cross-modal similarities are derived through learnable linear projections combined with mean pooling:
\begin{equation}
    \mathbf{S}_{VT} = \text{MLP}(\text{TopK}(\mathbf{R}\mathbf{C}^T)) + \text{MeanPool}(\mathbf{R}\mathbf{C}^T)
\end{equation}
Based on this sparse similarity structure, the adapter performs message passing to aggregate neighborhood information. Through iterative graph convolution, heterogeneous features are projected into a shared embedding space, producing standardized token representations aligned with the SKB.

\subsection{Dual-Granularity Confidence Filtering}
While the similarity matrix enables modal alignment, its distributional characteristics also reveal the semantic reliability of training samples. To defend against malicious semantic mismatch poisoning, our framework leverages the distributional characteristics of the similarity matrix to evaluate data reliability from two complementary perspectives: fine-grained token-level and coarse-grained sample-level.

At the fine-grained level, the system performs token-level alignment filtering. Instead of directly using a single diagonal response, we evaluate the local semantic consistency of each matched image-text pair through its local cross-modal similarity matrix. Specifically, for the $i$-th image-text pair, let $\mathbf{S}_{VT}^{(i)} \in \mathbb{R}^{n_r \times n_c}$ denote the local cross-modal similarity matrix associated with the $i$-th image-text pair. Following the strongest local matching principle, we first compute the row-wise and column-wise maximum responses and retain the top-$K$ values from each direction:
\begin{equation}
    \mathbf{q}_{i}^{I \rightarrow T}
    =
    \operatorname{TopK}
    \left(
    \left\{
    \max_{n \in [1,n_c]} (\mathbf{S}_{VT}^{(i)})_{mn}
    \right\}_{m=1}^{n_r}
    \right),
\end{equation}
\begin{equation}
    \mathbf{q}_{i}^{T \rightarrow I}
    =
    \operatorname{TopK}
    \left(
    \left\{
    \max_{m \in [1,n_r]} (\mathbf{S}_{VT}^{(i)})_{mn}
    \right\}_{n=1}^{n_c}
    \right).
\end{equation}
We then compute the directional local matching scores as
\begin{equation}
    p_i^{I \rightarrow T}
    =
    \frac{1}{K}\sum \mathbf{q}_{i}^{I \rightarrow T},
    \qquad
    p_i^{T \rightarrow I}
    =
    \frac{1}{K}\sum \mathbf{q}_{i}^{T \rightarrow I},
\end{equation}
and define the fine-grained alignment confidence as
\begin{equation}
    d_i
    =
    \frac{1}{2}
    \left(
    p_i^{I \rightarrow T}
    +
    p_i^{T \rightarrow I}
    \right).
\end{equation}
Low magnitude indicates weak local semantic correlation for that modal pair, suggesting potential feature mismatch.

At the coarse-grained level, the system performs sample-level discrimination filtering. This step assesses whether an image-text pair can be reliably distinguished from negative samples in the semantic space. Based on the fine-grained matching score, the discriminative strength of the $i$-th pair is quantified by the margin between its positive matching confidence and the average confidence of unmatched pairs in the same batch:
\begin{equation}
    r_i
    =
    d_i
    -
    \frac{1}{B-1}
    \sum_{j \neq i} d_{ij}^{-},
\end{equation}
where $B$ is the batch size, and $d_{ij}^{-}$ denotes the fine-grained matching confidence computed for unmatched image-text pairs. If the positive score fails to significantly exceed responses from unmatched pairs, the sample exhibits ambiguous semantic boundaries and cannot be effectively separated from inter-sample interference.

To adaptively filter reliable samples, two thresholds are generated based on the statistical distributions of $d_i$ and $r_i$ within each batch:
\begin{equation}
    \tau_d = \mu_d + \gamma_d \cdot \sigma_d, \qquad
    \tau_r = \mu_r + \gamma_r \cdot \sigma_r
\end{equation}
where $\mu_d$ and $\sigma_d$ denote the mean and standard deviation of the fine-grained alignment confidence, and $\mu_r$ and $\sigma_r$ denote the mean and standard deviation of the coarse-grained discrimination confidence. Only samples satisfying both
\begin{equation}
    d_i \ge \tau_d
    \qquad \text{and} \qquad
    r_i \ge \tau_r
\end{equation}
are retained for training.

\subsection{Confidence Weighted Aggregation and Distillation}
Building upon the dual-granularity filtering, the framework establishes a confidence-driven collaborative updating mechanism operating at both server and user sides.

At the server side, the system computes aggregation weights $w_k$ according to the proportion of retained high-confidence samples at user $k$, so that updates with clearer semantic alignment contribute more to the global model evolution. The global model is updated as
\begin{equation}
    \theta_{global}^{(t+1)} = \sum_{k=1}^K w_k \theta_k^{(t)}.
\end{equation}

At the user side, local training incorporates similarity-based distillation under the guidance of global semantic consensus. Specifically, after receiving the aggregated global model, each user applies the global model and the local model to the same local mini-batch, and uses the similarity matrix produced by the global model as a teacher signal to regularize the local similarity structure. The local objective is defined as
\begin{equation}
    \mathcal{L}_{local} = \mathcal{L}_{task} + \lambda_k \mathcal{L}_{distill},
\end{equation}
where $\lambda_k$ is a user-adaptive distillation weight determined by the confidence level of user $k$.

The local semantic matching objective $\mathcal{L}_{task}$ follows a bidirectional triplet ranking form defined on the cross-modal similarity matrix. Let
\begin{equation}
    s_{ij} = (\mathbf{S}_{VT})_{ij},
\end{equation}
where $s_{ii}$ denotes the similarity score of the matched image-text pair and $s_{ij}$ $(j \neq i)$ denotes the score of an unmatched pair. Then, the task loss is defined as

\begin{equation}
\begin{aligned}
\mathcal{L}_{task}
&=
\frac{1}{B}\sum_{i=1}^{B}
\left(
\left[\zeta - s_{ii} + \frac{1}{B-1}\sum_{j\neq i}s_{ij}\right]_+
\right.\\
&\qquad\left.
+ \left[\zeta - s_{ii} + \frac{1}{B-1}\sum_{j\neq i}s_{ji}\right]_+
\right),
\end{aligned}
\end{equation}
where $\zeta$ is a margin hyperparameter, $B$ is the batch size, and $[x]_+ = \max(x,0)$. 

Furthermore, the distillation term penalizes the discrepancy between the local similarity matrix $\mathbf{S}_k$ and the teacher similarity matrix $\mathbf{S}_k^{g}$ induced by the global model on the same batch, \emph{i.e.},
\begin{equation}
    \mathcal{L}_{distill} = \left\| \mathbf{S}_{VT,k} - \mathbf{S}_{VT,k}^{g} \right\|_F^2.
\end{equation}

For low-confidence users, a larger $\lambda_k$ is adopted to enforce stronger alignment with the global semantic consensus and suppress unreliable local drift. For high-confidence users, the distillation constraint is relaxed to preserve locally reliable semantic diversity.

\subsection{Simulation Results}
To evaluate the proposed framework, we construct a distributed FL-based multi-modal semantic alignment network with 10 heterogeneous users and one edge server. Some users are benign with clean image-text pairs, while the others are malicious and contain poisoned pairs in their local datasets. The poisoning rate is defined as the proportion of mismatched pairs in each malicious user's local dataset. A poisoned pair is constructed by replacing the original caption of an image with an unrelated caption from another image. By varying the poisoning rate, we evaluate the robustness of semantic alignment under increasing cross-modal mismatch contamination.

We evaluate the framework on the Flickr30K dataset \cite{young2014image}, which contains 31,000 images with 158,000 descriptive captions. User heterogeneity is simulated by adopting different pre-trained visual and textual encoder backbones across users, such as Faster R-CNN for images and BERT for text, to extract modality-specific features. During federated training, the modality-specific encoders are kept fixed, and only the lightweight multi-modal adapter is updated and aggregated. The adapter is trained with the Adam optimizer using a learning rate of $1\times10^{-4}$ and a batch size of $B=64$. The adapter maps heterogeneous features into a unified semantic space associated with the SKB.

We adopt RSUM as the evaluation metric, computed as the sum of Recall@1, Recall@5, and Recall@10 for both image-to-text and text-to-image retrieval. In this case study, RSUM serves as a measurable indicator of multi-modal semantic alignment quality, where a higher RSUM indicates more reliable image-text correspondence in the shared semantic space. All simulations are conducted on GPU clusters using NVIDIA V100 and L40 GPUs.

\begin{figure*}[t]
    \centering
    \begin{minipage}[t]{0.32\textwidth}
        \centering
        \includegraphics[width=\linewidth]{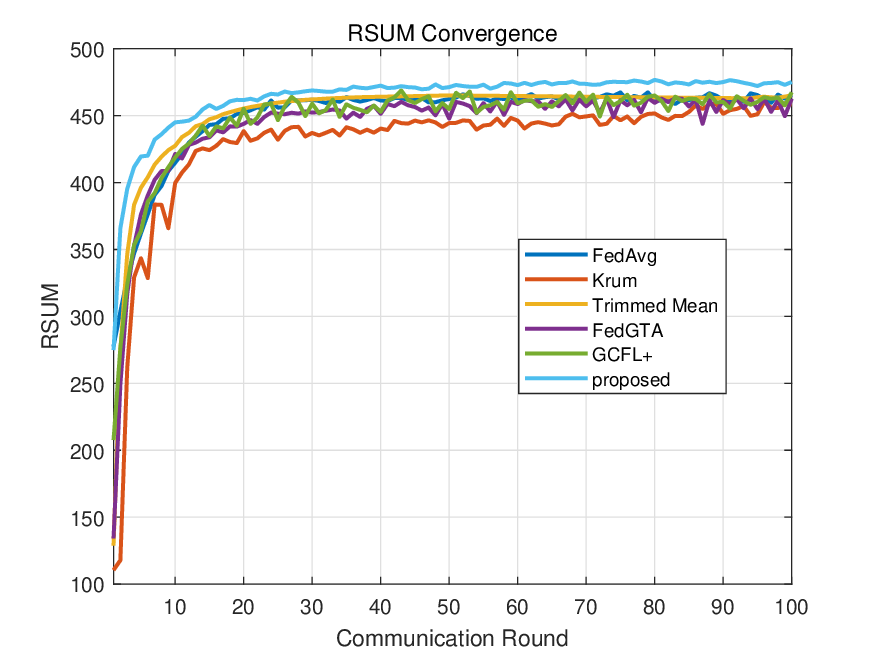}\\
        \small (a) RSUM convergence
    \end{minipage}
    \hfill
    \begin{minipage}[t]{0.32\textwidth}
        \centering
        \includegraphics[width=\linewidth]{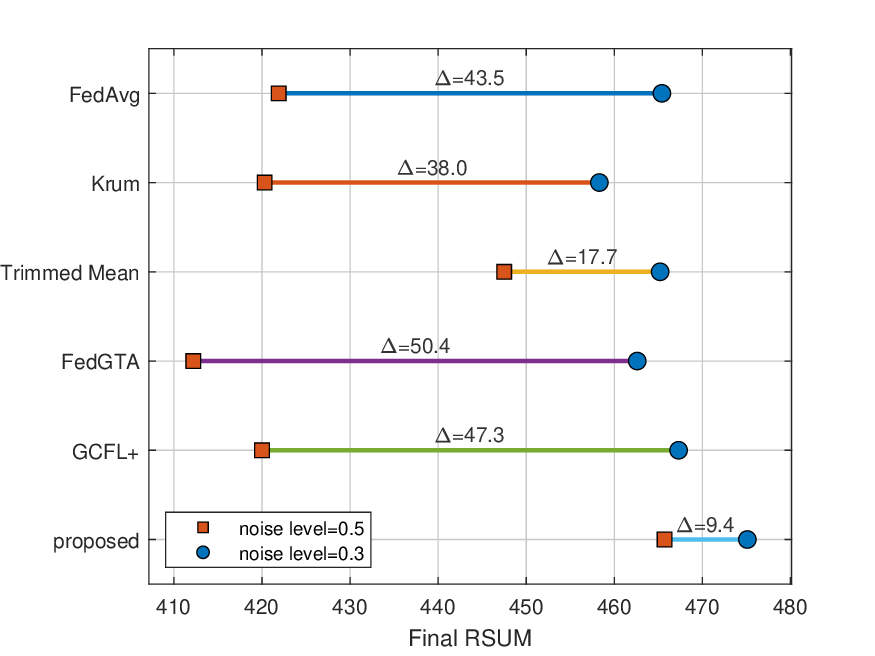}\\
        \small (b) RSUM drop
    \end{minipage}
    \hfill
    \begin{minipage}[t]{0.32\textwidth}
        \centering
        \includegraphics[width=\linewidth]{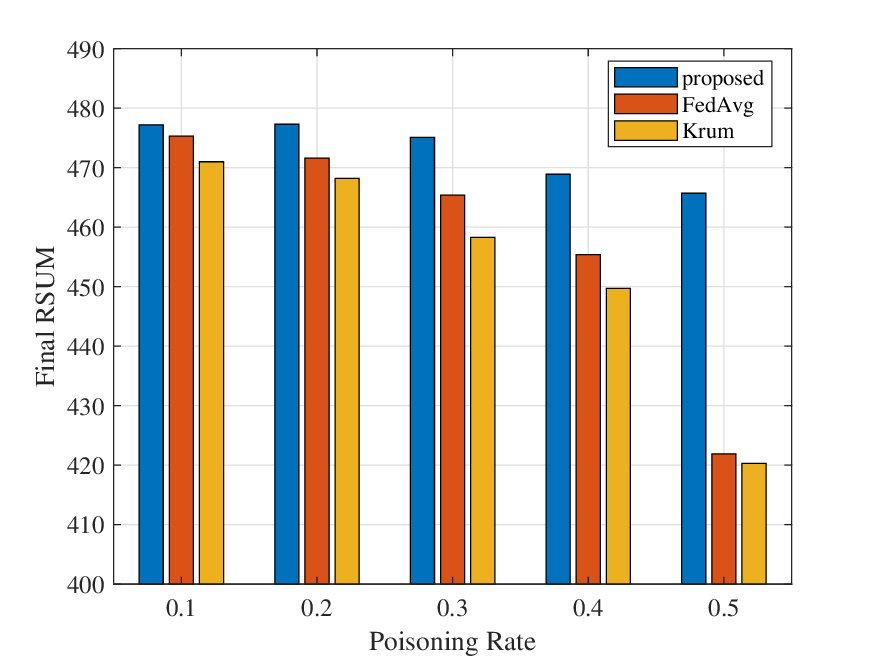}\\
        \small (c) Final RSUM
    \end{minipage}
    \caption{Performance evaluation under semantic mismatch poisoning: 
    (a) convergence comparison over communication rounds; 
    (b) performance drop when the poisoning rate increases from 0.3 to 0.5; 
    (c) final RSUM under poisoning rates from 0.1 to 0.5.}
    \label{fig:experiments}
\end{figure*}

We simulate the convergence performance under semantic mismatch poisoning. As shown in Fig.~\ref{fig:experiments}(a), the proposed framework achieves faster convergence and higher final RSUM than classic FL and representative Byzantine-robust aggregation methods, including FedAvg \cite{mcmahan2017communication}, Krum \cite{blanchard2017machine}, Trimmed Mean \cite{yin2018byzantine}, FedGTA \cite{li2024fedgta}, and GCFL+ \cite{xie2021federated}. This result shows that the proposed token-level and sample-level confidence filtering can better suppress unreliable cross-modal relations during local training, leading to more stable semantic alignment.

We further evaluate the robustness under different semantic mismatch poisoning rates. Fig.~\ref{fig:experiments}(b) compares the performance degradation $\Delta$ when the poisoning rate increases from 0.3 to 0.5. The proposed framework exhibits the smallest performance gap ($\Delta=9.4$), outperforming FedGTA ($\Delta=50.4$), GCFL+ ($\Delta=47.3$), FedAvg ($\Delta=43.5$), Krum ($\Delta=38.0$), and Trimmed Mean ($\Delta=17.7$). In addition, Fig.~\ref{fig:experiments}(c) reports the final RSUM of FedAvg, Krum, and proposed framework under poisoning rates from 0.1 to 0.5. Our framework consistently maintains higher RSUM as the poisoning rate increases, while FedAvg and Krum suffer a sharper performance drop at high poisoning rates. These results show that our framework maintains robust semantic alignment under different mismatch poisoning rates.




\section{Conclusion}
This paper investigated the security challenges in FL-based multi-modal multi-user semantic communication under semantic mismatch poisoning. Semantic mismatch poisoning corrupts the cross-modal correspondence used for local semantic alignment while keeping each individual modality plausible, making it difficult to detect from communication behavior or symbol-level validity alone. To address this problem, we proposed a secure and robust framework that combines a lightweight multi-modal semantic adapter, token-level and sample-level confidence filtering, and confidence-weighted aggregation. Simulation results showed that the proposed framework achieves more stable convergence and effectively reduces mismatch-induced performance degradation compared with classic FL and potential Byzantine-robust FL baselines.


\bibliographystyle{ieeetr}
\bibliography{ref}

\end{document}